# JCM-NN: Online Training of a Neural Network Convection Emulator Through the Dynamics and Physics of a Differentiable General Circulation Model

Yilun Han[1], LaKeta Kemp[2], Guang J. Zhang[1], and Duncan Watson-Parris[1,2]

[1]Scripps Institution of Oceanography, University of California San Diego, La Jolla, CA, USA

[2]Halicioglu Data Science Institute, University of California San Diego, La Jolla, CA, USA

Corresponding author: dwatsonparris@ucsd.edu

## Key Points:

- A convection emulator trained offline is trained online with gradients through the dynamics and physics of a differentiable GCM
- Gradients through the chaotic model are noisy, but growing windows, gradient clipping and a small learning rate made the training work here
- With ERA5 surface fluxes prescribed, online training improves precipitation, but free-troposphere temperature and moisture biases remain

## Abstract

Neural network parameterizations of moist physics are usually trained offline, and their errors appear only after coupling. Online training through a differentiable model could reduce such biases, but unstable gradients have hindered it. We couple ResCu, a convection emulator trained on superparameterized simulations, to the differentiable JAX Circulation Model with ECHAM physics and fine-tune it online against ERA5 with the adjoint through its dynamics and physics. To our knowledge, this is the first such fine-tuning of an offline-trained convection emulator. Lengthening the window from 1 to 4 days, clipping gradients and small learning rates mitigated the gradient explosion and made the training work here. With prescribed ERA5 surface fluxes, online training improves precipitation in 60-day hindcasts and stable five-year integrations. These fluxes preclude a like-for-like comparison with coupled forecast systems. Temperature and moisture biases remain in the free troposphere, although longer windows reduce them.

## Plain Language Summary

Climate models cannot resolve individual clouds and storms, so they estimate their effects with empirical relationships. Neural networks trained on cloud-resolving simulations can replace these relationships, but they are normally trained in isolation and often misbehave once they interact with the rest of the model. We implement such a neural network in a climate model in which every component can be differentiated. This lets us train the neural network while it runs inside the full model, by comparing the simulation with a reanalysis of temperature, humidity, winds and rain several days later. To keep the training stable, we take small steps, lengthen the training runs gradually and guard against unstable cases. This is a first demonstration that such training can work. The model trained in this way produces better rain forecasts than the network it started from and runs stably for years. Its surface heat and moisture fluxes are taken from the reanalysis, which gives it an advantage over forecast systems that compute their own. The main remaining error is an upper troposphere that is too warm and too moist. Longer training runs reduce this error, but part of it remains.

# 1. Introduction

General circulation models cannot resolve convection and clouds. The parameterizations that represent them rest on simplifying assumptions that do not always hold. As a result, biases in tropical precipitation and in its diurnal and intraseasonal cycles (Dai, 2006; Stephens et al., 2010) remain after decades of tuning (Mauritsen et al., 2012; Hourdin et al., 2017), and models differ in climate sensitivity, a spread that has been traced to convective mixing (Sherwood et al., 2014). Global storm-resolving and superparameterized models resolve convection explicitly and remove much of this error. Their cost, however, is one to several orders of magnitude too high for the long, many-member simulations that projections need (Khairoutdinov et al., 2005; Satoh et al., 2019). In hybrid modeling, a neural network trained on an expensive high-fidelity simulation recovers much of the accuracy of that simulation at a small fraction of the cost. Because the network replaces only the subgrid parameterizations, the hybrid model keeps the dynamical core, the conservation properties and the interpretability of its host (Reichstein et al., 2019; Eyring et al., 2024). Hybrid models with convection learned from superparameterized or storm-resolving simulations have progressed from aquaplanets (Rasp et al., 2018; Yuval & O'Gorman, 2020) to stable multi-year simulations with real geography (Wang et al., 2022; Han et al., 2023; Hu et al., 2025; Heuer et al., 2026).

Differentiable models have changed how such learned components can be trained. NeuralGCM couples a differentiable spectral dynamical core to learned physics. The whole model is trained against ERA5 on forecasts that are gradually lengthened from 6 hours to 5 days. Its forecast skill is comparable to that of operational systems, and its decadal simulations are stable (Kochkov et al., 2024). A later version adds satellite precipitation to the training targets (Yuval et al., 2026). Because the learned physics is trained while coupled to the dynamics, its online behavior is more consistent with its skill in training. The drawback is that the network must represent all of the physics. Independent tests find that its circulation variability is largely realistic (Baxter et al., 2026) but that its response to strong forcing departs from that of physics-based models (Duan et al., 2025; Z. Chen et al., 2026). The JAX Circulation Model (JCM) follows the same idea of a fully differentiable model and uses the same dynamical core, but it keeps the explicit physics of a conventional climate model. It is written entirely in JAX, with SPEEDY physics in the released version (Davenport et al., 2026) and the ECHAM6 parameterizations (Stevens et al., 2013), radiation included, in its development branch (Watson-Parris et al., 2026). Any parameter or network weight can be trained through the full model.

ResCu is a convection emulator trained on the embedded cloud-resolving model of superparameterized CAM (SPCAM; Khairoutdinov et al., 2005). Coupled to CAM5, it runs for a decade, reproduces the precipitation of SPCAM and generalizes to a warmer climate (Han et al., 2025). Like every hybrid model of this kind, it was trained offline, one time step at a time. A scheme that is skillful offline is not necessarily stable or accurate online, because the coupled model can drive the network into states that its training data never contained (Brenowitz & Bretherton, 2018; Lin et al., 2026). Earlier hybrid models therefore needed extra measures to run stably. They removed network inputs that caused instability (Brenowitz & Bretherton, 2019; Brenowitz et al., 2020), built physical constraints into the scheme (Yuval & O'Gorman, 2020) or mixed the network with a conventional scheme (Heuer et al., 2026). The skill of an offline scheme is also limited by its training target, here SPCAM and its biases. Online training in the host model would address both limits (Schneider et al., 2017), but unstable gradients have hindered it. Other forms of online training avoid the adjoint of the host model. The network learns from a high-resolution model that runs alongside (Rasp, 2020) or from the states of its own coupled runs (J. Chen et al., 2025). Physics-based models have also been corrected toward reanalysis or high-resolution targets (Bretherton et al., 2022; Arcomano et al., 2023). To our knowledge, no neural-network convection emulator has yet been trained by the gradient through both the dynamics and the physics of a general circulation model. Here we put ResCu into JCM and train it through the coupled model against the ERA5 state and precipitation. We call the resulting model JCM-NN.

In JCM, the convection emulator is trained together with the processes that force it, and the gradient passes through all of them. Our contribution is a first demonstration that this adjoint training can work. We report the choices of window length, loss, learning rate and gradient control that worked here. We then show what the training changes in 60-day hindcasts and in five-year integrations, with NeuralGCM and the ECMWF extended-range reforecasts as context.

## 2. Model, Data and Online Training

### 2.1 JCM with ECHAM physics, and ResCu

Online training needs a model in which every step can be differentiated. JCM is such a model, written in JAX around the Dinosaur spectral dynamical core of NeuralGCM (Kochkov et al., 2024; Davenport et al., 2026). We use the ECHAM physics of the development branch (Watson-Parris et al., 2026), a port of the ECHAM6 parameterizations (Stevens et al., 2013) to JAX with RRTMGP radiation (Pincus et al., 2019), TKE vertical diffusion, the Sundqvist cloud fraction scheme (Sundqvist et al., 1989) and mass-flux convection (Tiedtke, 1989; Nordeng, 1994). We run it at T63 with 38 hybrid levels and a 30-minute time step (Text S1). Because the model is a single JAX program, reverse-mode automatic differentiation gives the gradient of any scalar output with respect to any parameter, through the dynamics and all physical processes. Davenport et al. (2026) use this gradient to calibrate SPEEDY parameters, and we use it to train the weights of a neural network.

The network that we train is ResCu, the convection emulator of the hybrid climate model of Han et al. (2025). It is a 22-layer residual network of one-dimensional convolutions along the vertical, applied to the 30 levels of the CAM5 column. It takes the temperature and humidity profiles, their large-scale advective tendencies, the surface sensible and latent heat fluxes and four other surface and insolation fields. Two memory blocks carry the inputs and outputs of the two previous time steps (Text S1). It returns the convective heating and moistening and the cloud liquid and ice condensate, and the surface precipitation is the column integral of the convective moisture sink. ResCu was trained offline on one year of SPCAM output. In this paper, the offline-trained network is ResCu with these published weights, and the online-trained network is the same network after the training of Section 2.3.

### 2.2 JCM-NN implementation

JCM-NN is JCM with the ECHAM physics in which ResCu replaces the host convection scheme (Figure 1a). In each time step, ResCu is called after the dynamics and before the cloud scheme and radiation, and its heating and moistening are applied as the convective tendencies of the column. Its cloud liquid and ice replace the cloud liquid and ice of the host. The host physics then continues from this state. The Sundqvist scheme diagnoses the cloud fraction from the relative humidity, and RRTMGP uses this cloud fraction when it is called, every fourth step. For radiation, the one-moment cloud physics of the host is used. The droplet number is prescribed, and the effective radius of cloud ice is computed from the ice mass (Lohmann & Roeckner, 1995). The humidity and condensate that ResCu produces therefore change the cloud fraction and the radiative heating that the network sees at later steps. The network acts only on the levels below 100 hPa, where the training loss is defined.

The surface sensible and latent heat fluxes are prescribed from ERA5 in both the training and the evaluations, which isolates the atmospheric physics from the land and ocean surface.The fluxes are those of the dates being simulated, in the hindcasts as well as in the training, so the model receives information about the verifying weather that a coupled forecast system does not have. Because the latent heat flux is prescribed, the ERA5 evaporation also sets the global mean precipitation of a free run. All parts of the model are differentiable, including the cloud scheme and radiation, and no stop-gradient is applied to any term.

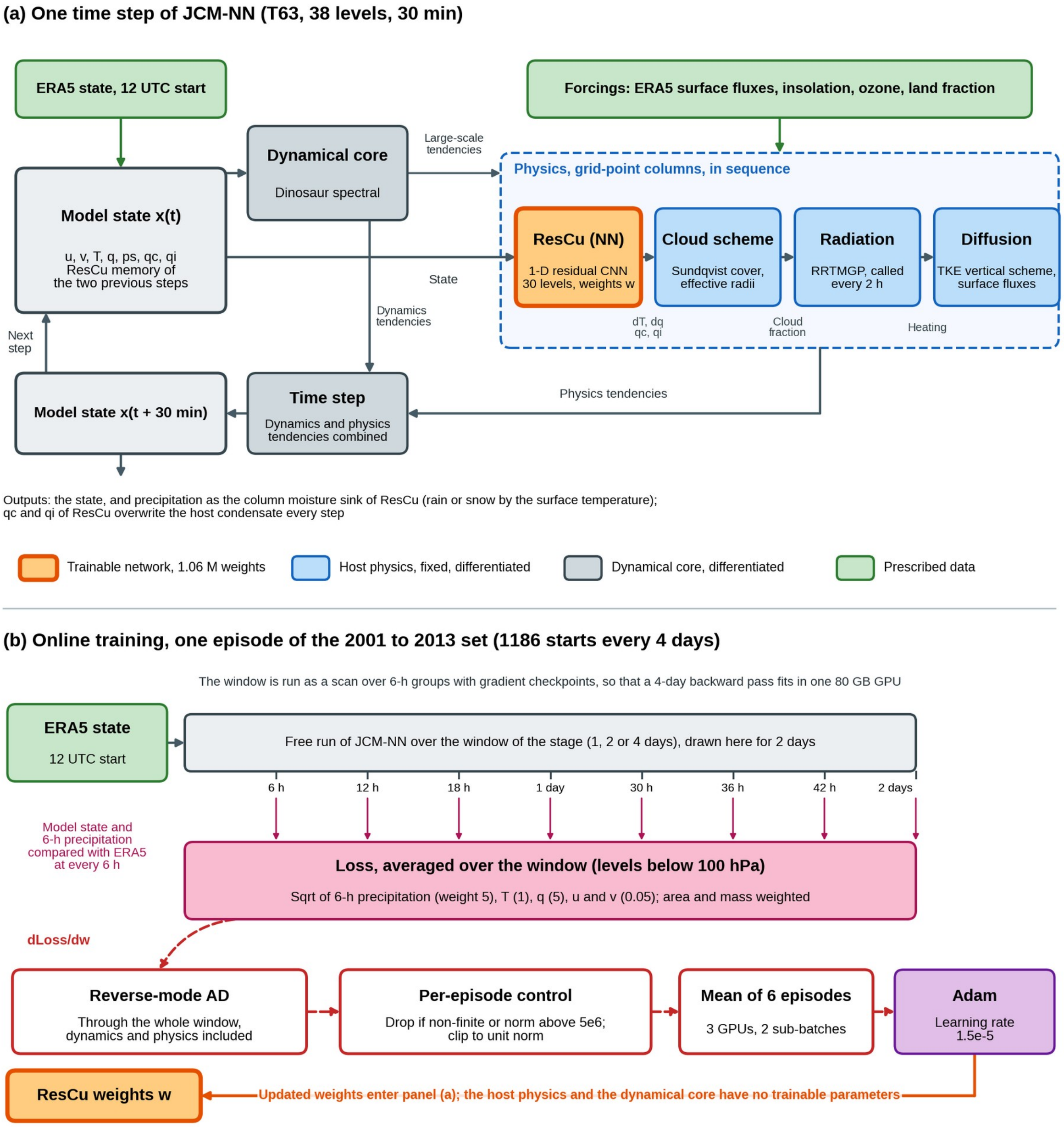

**Figure 1.** JCM-NN and its online training. (a) One 30-minute time step. The model state feeds the dynamical core and the physics, in which the trainable convection emulator ResCu comes before the cloud scheme, radiation and vertical diffusion of the host. The dynamics and physics tendencies are then combined into the next state. (b) One training episode. A free run from an ERA5 state is compared with ERA5 every 6 hours, and the loss is averaged over the window. Reverse-mode automatic differentiation carries the gradient back through the whole window to the network weights. The gradient of each episode is dropped or clipped, the gradients are averaged over the episodes of an update, and the mean is passed to Adam.

### 2.3 Training data and training

The network is trained on short forecasts. Each training episode starts from an ERA5 state at 12 UTC and runs freely in the coupled model for 1, 2 or 4 days, depending on the training stage (Figure 1b). Episodes start every 4 days from 2001 to 2013, which gives 1186 episodes, and 2014 is held out for evaluation. Every 6 hours, the loss compares the forecast with ERA5. It is a weighted sum of mean squared errors for the 6-hour precipitation, temperature, specific humidity and the two wind components (weights 5, 1, 5 and 0.05; Text S2, Table S1). Precipitation needs its own form, because a few grid points with intense convection would dominate a plain squared error. We compare the square root of the precipitation, so that light and moderate rain also count. The square root also reduces the gradient from the most intense convection, where the backward pass is least stable. The precipitation target is ERA5 and not IMERG, because it is consistent with the ERA5 humidity and evaporation that the model is also given. The targets must agree, because precipitation is the column moisture sink of ResCu. NeuralGCM is trained on IMERG, but it predicts the rain with a separate network (Yuval et al., 2026).

Training starts from the offline-trained network and lengthens the window in stages. NeuralGCM uses the same strategy, with gradually longer forecasts against ERA5 and the Adam optimizer (Kochkov et al., 2024). The difference is that NeuralGCM learns all its physics from random weights. We train only the convection, start from a network that is already skillful offline, and the gradient must pass through the explicit physics. The network evaluated in Section 3 was trained in two passes. The first pass used an earlier configuration and lengthened the window from 12 hours to 4 days. Radiation was excluded from its backward pass, so the cloud condensate received no training signal and no cloud-radiation interaction entered the gradient. The second pass used the configuration described here, in which the gradient through radiation is restored. It started from the first-pass weights and ran three epochs with 2-day windows and two epochs with 4-day windows (Table S2, Figures S1 and S2).

The gradient of the loss with respect to the network weights passes through every step of the forecast and every process in it. The loss grows only moderately with the window length. In the second pass, its epoch mean is about 7 with 2-day windows and about 10 with 4-day windows. The gradient norm varies much more. Its median is a few hundred at both window lengths, but the largest values reach $O(10^8)$ with 2-day windows and $O(10^{10})$ with 4-day windows. The episodes with the largest gradients are not the same from one epoch to the next. Such growth is expected for the adjoint of any chaotic model when the window approaches the predictability time (Lea et al., 2000; Metz et al., 2021).

We control the gradient in four steps (Text S3). First, we drop an episode if its loss or gradient is not finite, or if its gradient norm is above $5 \times 10^6$, because its backward pass has become unstable. Second, we clip each remaining gradient to at most unit norm, so that no single episode can dominate the update. Third, we average the gradients over the remaining episodes. Finally, we pass the mean to Adam (Kingma & Ba, 2014) with a learning rate of $1.5 \times 10^{-5}$. A rising fraction of dropped episodes warns us that the training is becoming unstable. With the offline-trained network, two thirds of the episodes are dropped at 4-day windows, whereas only 3 to 5 percent are dropped in the 4-day epochs of the second pass.

### 2.4 Model integration and comparison

The first test is the forecast. We run twelve 60-day forecasts, one from the 15th of each month of the held-out year 2014, with both the offline-trained and the online-trained network. Daily precipitation is scored against IMERG V06 (Tan et al., 2019) with the global area-weighted root-mean-square error (RMSE) and the pattern correlation between 20S and 20N (Text S4, Table S3). Two forecast systems give the context. We run the same starts with the stochastic NeuralGCM precipitation model (Yuval et al., 2026), both as a single member and as an 8-member ensemble. NeuralGCM can generate any number of members from different random seeds. We chose eight, close to the 11 members of the ECMWF extended-range reforecasts from the S2S database (Vitart et al., 2017), with which we also compare. The three systems do not receive the same information. JCM-NN is given the ERA5 surface sensible and latent heat fluxes of the verifying days, whereas the ECMWF reforecasts are coupled forecasts and NeuralGCM is given sea surface temperature and sea ice only. Beyond the first days, the comparison could therefore be unfair to NeuralGCM and to the ECMWF system. We show both as context and not as a ranking.

The second test is the climate. We run the model freely from 1 January 2000 with prescribed ERA5 fluxes. The training stages are compared over the first year, and the offline-trained and final networks over five years. These years overlap the training period, so the free runs are not an out-of-sample test. Precipitation is compared with the IMERG climatology of the matching months, and the zonal-mean temperature and humidity with the ERA5 climatology of 1990 to 2010 (Hersbach et al., 2020).

## 3. Results

### 3.1 Forecasts to 60 days

JCM-NN keeps the main rain bands in place through the whole forecast (Figure 2). In the mean over the 12 starts, the Asian monsoon rain, the South Pacific Convergence Zone (SPCZ) and the Atlantic Intertropical Convergence Zone (ITCZ) lie at their observed locations on days 1, 15, 30 and 46, the last day of the ECMWF reforecasts. The ECMWF and NeuralGCM ensemble means look different from day 15 on. Their members have diverged by then, and the average keeps only the features that the members share. Much of the fine-scale rain structure (features a few grid cells across) is lost, especially outside the tropics. The maps therefore compare a single deterministic forecast with ensemble means, and a sharper rain field does not mean higher skill.

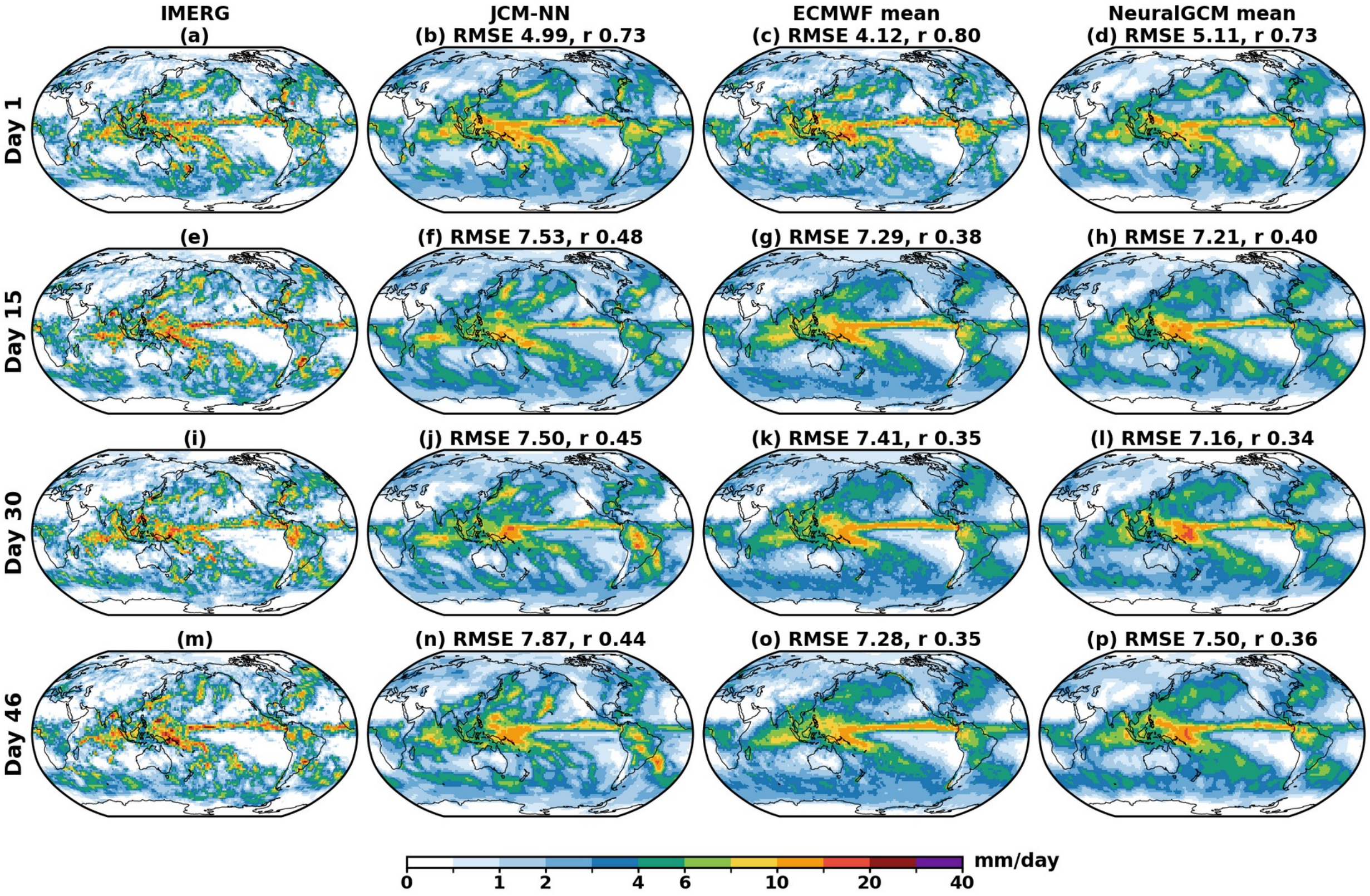

**Figure 2. Precipitation in the 60-day hindcasts.** Daily precipitation averaged over the 12 held-out 2014 starts at lead days 1, 15, 30 and 46 (rows), for IMERG, JCM-NN, the ECMWF extended-range 11-member mean and the NeuralGCM 8-member mean (columns). The panel titles give the RMSE (mm/day) and the tropical pattern correlation r against IMERG at that lead day, computed for each start and then averaged over the starts.

The precipitation skill of JCM-NN falls with lead day in two stages (Figure 3). On day 1, the RMSE averaged over the 12 starts is 4.99 mm/day and the tropical pattern correlation is 0.73. The correlation falls to 0.51 by day 10, as the forecast loses the weather of its initial state. It then stays near 0.4 to day 60, because the tropical rain bands remain where they are observed (Figure 2). The offline-trained network does not keep them (Figures S3 and S4). Its day-1 RMSE is 5.80 mm/day, and its correlation falls from 0.63 on day 1 to 0.30 by day 5 and to below 0.1 by day 30. Online training improves all 12 starts, so offline training alone is not enough in a new host model.

In the first two weeks, the skill comes from the initial state. On day 1, the ECMWF 11-member mean is the most accurate (4.12 mm/day and 0.80). JCM-NN is close to a single NeuralGCM member, which has 5.36 mm/day and 0.70. This member is the first of the eight and a typical one. The models then lose the observed rain pattern at different rates. By day 10, the correlation is 0.51 for JCM-NN, 0.47 for the NeuralGCM 8-member mean, 0.45 for the ECMWF mean and 0.35 for the single NeuralGCM member.

Beyond two weeks, the daily weather is no longer predictable from the initial state, and the scores test the climate of each model under its boundary conditions (Watson-Parris, 2021). A single forecast places rain systems at wrong positions, whereas an ensemble mean averages them out (Figure 2), which lowers the RMSE. The NeuralGCM 8-member mean therefore has a lower

RMSE than JCM-NN at every lead after day 1, and the single member a higher one, on 11 of the 12 starts in the 60-day mean. NeuralGCM is trained with a probabilistic score to produce a good ensemble and not the best single forecast. The correlation of JCM-NN, which keeps its rain bands in place, is higher than that of the NeuralGCM mean from day 9 on and of the ECMWF mean beyond day 15. This is not evidence of an advantage. The boundary conditions of JCM-NN include the ERA5 surface fluxes of each day, which carry part of the observed rain pattern, and its day-to-day variability may be weaker than observed. Hindcasts with climatological fluxes would test this effect, but we have not run them, and we have not tested the differences at single leads against the spread over the 12 starts.

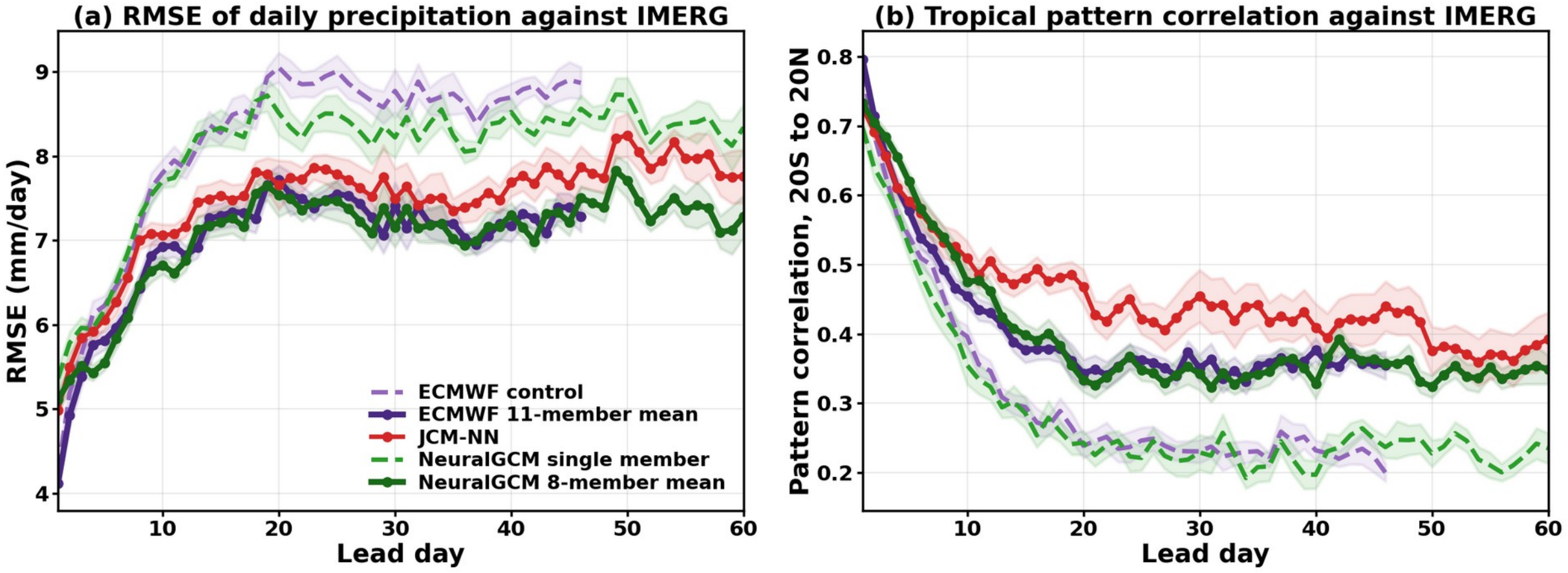

**Figure 3.** Precipitation skill by lead day. (a) Area-weighted RMSE and (b) tropical pattern correlation (20S to 20N) of daily precipitation against IMERG, averaged over the 12 held-out 2014 starts. JCM-NN (red), a single NeuralGCM member (dashed green) and the NeuralGCM 8-member mean (solid green) are shown to day 60, and the ECMWF control (dashed purple) and 11-member mean (solid purple) to day 46. Shading is the standard error over the starts.

## 3.2 The free-running climate

The second test is the climate of the free-running model with prescribed ERA5 surface fluxes. Over five years, the total energy and the precipitable water of JCM-NN show no drift. The run with the offline-trained network is equally stable, but its rain pattern is far from IMERG. In CAM5, the same ResCu reproduces the precipitation of its training model for a decade (Han et al., 2025). In JCM, its five-year mean precipitation has an RMSE of 1.73 mm/day and a pattern correlation of 0.66, and in its first year the tropical troposphere is 1 to 4 K too cold (Figure S2). Online training brings the rain pattern close to IMERG (Figure 4). The RMSE falls to 1.10 mm/day and the correlation rises to 0.89. The NeuralGCM AMIP run for 2001 to 2005, also trained on satellite precipitation, reaches 0.74 mm/day and 0.96. Both global means exceed IMERG by about 0.3 mm/day. The remaining errors of JCM-NN are regional. The SPCZ extends too far east, and rain is overestimated over the north-west Pacific. Rain is underestimated over the Maritime Continent, the Amazon and the Bay of Bengal, but in all three regions it is closer to IMERG than with the offline-trained network. Over the Maritime Continent, the mean is 6.4 mm/day, against 4.5 before online training and 7.1 in IMERG.

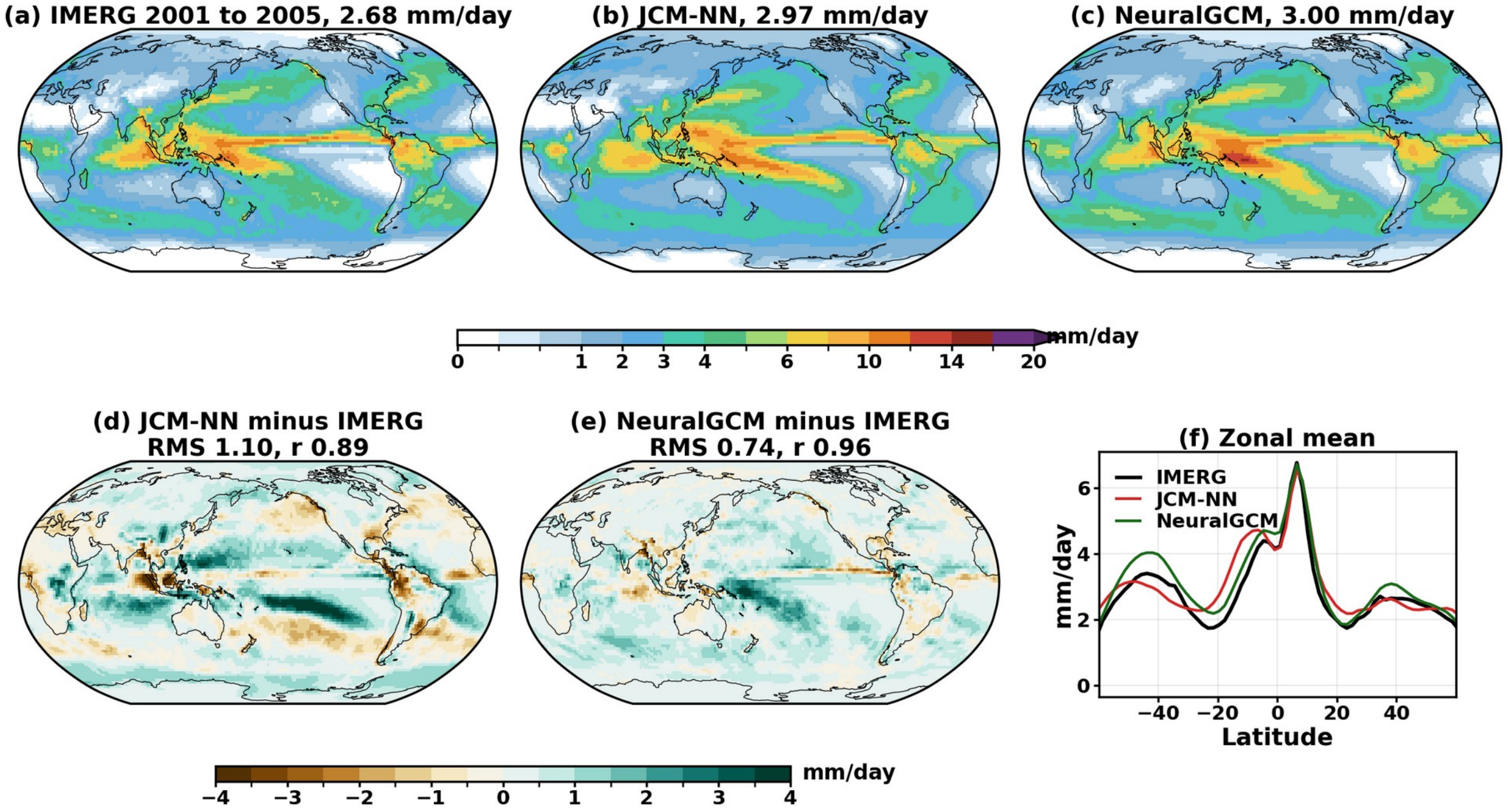

**Figure 4.** Five-year mean precipitation. (a) IMERG 2001 to 2005, (b) JCM-NN with prescribed ERA5 surface fluxes, months 3 to 60 of the free run, (c) the NeuralGCM AMIP run for 2001 to 2005, (d, e) their differences from IMERG and (f) the zonal means. The titles give the global means in (a to c) and the RMS difference (mm/day) and pattern correlation r in (d, e).

The timing of the rain within the day comes from the training data (Figure S5). JCM-NN is trained on the precipitation of ERA5. ERA5 assimilates satellite and other observations, but its rain is a short forecast of the model used for the reanalysis (Hersbach et al., 2020), and models with parameterized convection commonly rain too early over land (Dai, 2006). In summer, the rain of ERA5 over land peaks near 14 local solar time. JCM-NN mostly follows it and peaks near 15, whereas IMERG peaks in the evening, near 20. The mean phase error over land is 4.9 hours for JCM-NN, 4.6 for ERA5 and 3.1 for NeuralGCM, which is trained on IMERG.

The rain improved through the training stages, but the mean state moved away from ERA5. Most of the reduction in the first-year precipitation error came from the first pass, which restored the Pacific ITCZ and lowered the error from 1.82 mm/day for the offline-trained network to 1.41 mm/day (Figure S1c, d). The second pass lowered it further to 1.25 mm/day (Table S2). Over the same stages, the tropical troposphere warmed and moistened, although temperature and humidity are part of the loss (Figure S2). The tropical temperature bias at 250 hPa changes from −3.7 K with the offline-trained network to 15.5 K after the 1-day stage of the first pass. Longer windows bring the state back, but not completely. The bias is 6.5 K at the end of the first pass, 8.3 K after the 2-day stage of the second pass and 4.8 K at its end, where the tropical humidity at 850 hPa is still 2.3 g/kg too high. Behind these temperature and humidity biases, the tropical relative humidity and cloud fraction are also higher than with the offline-trained network, and the online training does not optimize them effectively. The two are linked, because the online-trained network leaves too much water vapor in the upper troposphere, and the cloud scheme of the host turns high relative humidity into cloud. The winds follow the temperature. The warm bias is larger in the tropics than at high latitudes, which strengthens the westerlies on the poleward side of the jets. At 200 hPa between 45 and 65 degrees, they are 5 to 9 m/s too strong after the 1-day stage and 4 to 5 m/s at the end of the training. The upper branch of the Hadley circulation near 10S, 2.2 m/s in ERA5, weakens to 0.4 m/s after the 1-day stage and returns to 1.6 m/s at the end.

## 4. Summary and Discussion

Two conclusions follow from the training sequence. First, a convection emulator trained offline on SPCAM can be trained further online in a different host model, with the cloud scheme and radiation included in the gradient. This online training lowers the five-year precipitation error from 1.73 to 1.10 mm/day. The temperature and humidity of the free troposphere do not improve in the same way and remain the main problem. Most of the gain in precipitation came from the first pass, without the gradient through radiation. The second pass keeps this gain when the gradient also passes through clouds and radiation. The training needed about 4,500 updates, against 25,000 to 43,000 for NeuralGCM, which learns all its physics (Figure S6). Second, the training that worked here was gradual. The window was lengthened step by step, the learning rate was two orders of magnitude below the offline value, and gradients were clipped. Two passes could also help, the first without radiation in the gradient. These choices were not tested by ablation in the final configuration. Gradients through several days of a chaotic model with parameterized physics remain hard, but they can be made to work, which reopens a route to reducing persistent model biases.

Several limitations remain. JCM-NN is deterministic, but it is compared with a stochastic model that is designed to run as an ensemble. An ensemble of JCM-NN would be the fair test (Yuval et al., 2026; Z. Chen et al., 2026). The surface fluxes are also prescribed in all training and in every comparison of Section 3, so the runs test the atmospheric physics and not the coupled model. With an interactive surface, the fluxes would respond to the near-surface state that the network changes, and the errors of the network could feed back through the surface exchange. Coupling the network to the interactive surface of the host is the next step. Finally, ResCu generalizes to a warmer climate in CAM5 (Han et al., 2025), but we cannot test this here, because the prescribed ERA5 fluxes belong to the present climate.

A further concern is the thermodynamic drift that the training leaves in the free troposphere. We interpret it as a cloud and radiation problem and not as a convection problem alone. If the network moistens the upper troposphere too much, the relative humidity and the cloud cover increase, and the longwave heating of these clouds warms the column below. Online training corrects this error only indirectly, because the heating comes from the cloud and radiation schemes and not from the network. In NeuralGCM, by contrast, the learned physics produces the total heating and moistening and is optimized on them directly. We also expect this feedback to develop over weeks, far beyond a 4-day window. This explanation is a hypothesis. The same coupling between humidity, clouds and radiative heating also set the biases of these networks in CAM5 (Han et al., 2026). In the backward pass, the same feedback can be a source of chaotic gradients. We strongly suspect that this is why two passes worked here, the first being closer to the training of NeuralGCM. A single pass with clouds and radiation in the gradient failed partway in our limited tests. Diagnosing and mitigating this feedback needs more work.

## Open Research

The JCM-NN code, the offline-trained and online-trained network weights and the data of Figures 2 to 4 are archived on Zenodo (Han & Watson-Parris, 2026). The JCM-NN code is also available at https://github.com/Alanhan1993/rescu-jcm-online-training. It uses the JCM source code with the ECHAM physics package, available at https://github.com/climate-analytics-lab/jax-gcm (Davenport et al., 2026; Watson-Parris et al., 2026), at commit 7bc3db79 of the dev branch (11 October 2026). The model and its training run in JAX (Bradbury et al., 2018), available at https://github.com/jax-ml/jax. The ResCu architecture and the SPCAM training data are described in Han et al. (2025) and archived at https://doi.org/10.5281/zenodo.17127771. ERA5 (Hersbach et al., 2020) was obtained from the Copernicus Climate Data Store and IMERG V06 (Tan et al., 2019) from the NASA GES DISC. The ECMWF extended-range reforecasts are from the S2S database (Vitart et al., 2017). NeuralGCM checkpoints and AMIP simulations are from Kochkov et al. (2024) and Yuval et al. (2026).

## Conflict of Interest Disclosure

The authors declare there are no conflicts of interest for this manuscript.

## Acknowledgments

DWP and LK acknowledge funding from U.S. National Science Foundation award 2441832. LK also acknowledges support through a GEM Foundation Fellowship. YH and GZ are supported by the U.S. Department of Energy's (DOE) Scientific Discovery through Advanced Computing (SciDAC) program via a partnership between the Office of Biological and Environmental Research (BER) and the Office of Advanced Scientific Computing Research (ASCR) and by BER's Earth System Model Development and Analysis (ESMDA) program under Award Numbers DE-SC0022064 and DE-SC0023069. The authors also acknowledge the use of AI-powered tools, including Anthropic's Claude, for assistance with code development and language refinement during manuscript preparation.

# Supporting Information for “JCM-NN: Online Training of a Neural Network Convection Emulator Through the Dynamics and Physics of a Differentiable General Circulation Model”

Yilun Han[1], LaKeta Kemp[2], Guang J. Zhang[1], and Duncan Watson-Parris[1,2]

[1]Scripps Institution of Oceanography, University of California San Diego, La Jolla, CA, USA
[2]Halicioglu Data Science Institute, University of California San Diego, La Jolla, CA, USA

## Contents of this file

- Text S1 to S4
- Figures S1 to S6
- Tables S1 to S3

## Introduction

This file gives details that the main text does not give, in five Texts, six Figures and three Tables.

## Text S1. Host model and coupling of the network

The host is the development branch of the JAX Circulation Model (JCM; Davenport et al., 2026; Watson-Parris et al., 2026), as described in Section 2.1 of the main text. This text adds the settings that are not given there. Humidity is transported with a semi-Lagrangian scheme, and a global mass fixer is applied to it at every step. The radiative heating is computed every 2 hours and reused between the calls. The vertical diffusion includes the ECHAM surface layer, and an 8-level sponge acts at the model top. All outputs of ResCu are set to zero above 100 hPa.

ResCu (Han et al., 2025) has 128 filters per layer and about one million trainable parameters. The four surface and insolation fields among its inputs are the surface pressure, the insolation at the model top, the surface upward longwave flux and the land fraction.

The 30 levels of the CAM5 column are the lower part of the 38 hybrid levels of the grid, so ResCu operates on them without vertical interpolation. The eight levels between the CAM5 lid at 2.3 hPa and the model top cover the upper stratosphere and mesosphere, where ResCu does not act. The two memory blocks of ResCu are part of the model state and are filled with the first two steps of the host physics after a cold start. The first training pass (Section 2.3 of the main text) used two further components of the CAM5 hybrid model of an unpublished paper (Han et al., submitted to Journal of Advances in Modeling Earth Systems; https://doi.org/10.5281/zenodo.24093630). The first is a cloud network that predicts the cloud fraction from the temperature, specific humidity, cloud liquid and cloud ice predicted by the model. It also predicts the droplet and ice crystal number concentrations, from which the first pass computed the effective radii. The second is a relaxation of relative humidity above 100% toward saturation with a time scale of 24 hours. Neither is used in the second pass, which takes the cloud fraction and the one-moment radii from the host. Radiation was also excluded from the backward pass of the first pass by a stop-gradient. The reason was practical. Radiation was slow in the JCM version of that time and was affordable only in the forward integration, so the model still computed the radiative heating of the clouds, but no gradient passed through it. The cloud network and the cloud condensate of ResCu act on the model only through radiation, so neither received a direct training signal in this pass. A later version of JCM made the radiation fast enough for the backward pass, and the second pass restored its gradient. In hindsight, the stop-gradient also kept the interaction between clouds and radiation out of the gradient of the first pass. This gradient reached the network through its heating, moistening and precipitation and through the dynamics, which is closer to the training of NeuralGCM. We suspect that this helped the first pass to establish the precipitation pattern before the second pass added the gradient through clouds and radiation (Section 4 of the main text). This is a hypothesis and was not tested by ablation.

Sea surface temperature, sea ice and the land surface state follow the host boundary files for the year of each episode. The prescribed surface sensible and latent heat fluxes are read from 6-hourly ERA5 for 2000 to 2014.

## Text S2. Loss function

Before each episode, the host is spun up for one day from the ERA5 state of the previous day with the network active. The episode then starts from the ERA5 state at 12 UTC and is integrated for W steps. The state is compared with ERA5 at the 6-hourly instants inside the window (every 12 steps), and precipitation is compared as 6-hour accumulations. The loss of one episode is

$$L = 5 L_P + L_T + 5 L_q + 0.05 L_U \tag{S1}$$

with the precipitation term

$$L_P = \langle \cos\varphi \left( \sqrt{P + 0.1} - \sqrt{P_{ERA5} + 0.1} \right)^2 \rangle \tag{S2}$$

where the angle brackets denote the mean over the 6-hour blocks and the grid points, P is the model precipitation accumulated over a 6-hour block in mm, $P_{ERA5}$ the ERA5 total precipitation of the same block, and φ the latitude. The state terms are mass-weighted mean squared errors at the 6-hourly instants,

$$L_T = \langle \cos\varphi \sum_{k=1}^{K} w_k \left( T_k - T_k^{ERA5} \right)^2 \rangle, w_k = \Delta p_k / \sum_{j=1}^{K} \Delta p_j \tag{S3}$$

where the mean is over the 6-hourly instants and the grid points, k runs over the K levels with p > 100 hPa and $\Delta p_k$ is the pressure thickness of level k, and $L_q$ and $L_U$ are defined in the same way for specific humidity in g/kg and for the two horizontal wind components together in m/s over the same levels. Table S1 lists the four terms.

The gradient of the precipitation term reaches every level of the drying profile in proportion to its mass, because the precipitation is a column integral. Through the humidity, the clouds and the radiation of the following steps, it also reaches the heating profile.

**Table S1.** Terms of the training loss (Text S2), all area weighted with the cosine of latitude. The weights were chosen with the aim that precipitation, temperature and humidity contribute comparably to the gradient, a balance that was measured with an earlier set of weights and not again with these.

| Term | Compared with ERA5 | Form | Weight | Reason for the form |
| --- | --- | --- | --- | --- |
| Precipitation | 6-hour accumulation in mm | Squared error of the square root, with an offset of 0.1 mm (S2) | 5 | See Section 2.3 of the main text for the square root. The offset keeps the gradient finite at zero rain |
| Temperature | Profile at the 6-hourly instants in K | Mass-weighted squared error over the levels below 100 hPa (S3) | 1 | The mass weighting makes a level count in proportion to its air mass, so the term measures the error of the column heat content. Above 100 hPa the network does not act, and with the terms extended to the model top the stratospheric errors dominated the gradient |
| Specific humidity | Profile at the 6-hourly instants in g/kg | As for temperature | 5 | The term measures the error of the column water content, the budget on which the precipitation term also acts |
| Horizontal wind | Both components at the 6-hourly instants in m/s | As for temperature | 0.05 | Kept small, because synoptic error growth inside the window is not under the control of convection |

## Text S3. Gradient through the differentiable model and its control

An episode integrates the model state over W steps from its ERA5 start,

$$x_{n+1} = M(x_n, \theta), n = 0, \ldots, W - 1 \tag{S4}$$

where M is one 30-minute step of the coupled model and θ the network weights. The state also carries the precipitation accumulated in each 6-hour block, and the start state is data that does not depend on θ. The loss of the episode is the sum of the contributions of the 6-hour instants, the terms of Text S2 divided by the number of instants,

$$L = \sum_{k=1}^{W/12} \ell(x_{12k}, y_{12k}) \tag{S5}$$

with y the ERA5 state and precipitation.

The gradient of this loss follows from the chain rule, and the rule is the same for any model that is integrated step by step. The weights enter every step, so they affect the loss through all W steps. Let $\lambda_n$ be the gradient of the loss with respect to the state $x_n$. The state $x_n$ affects the loss in two ways, directly when step n is a 6-hour instant, and through the next state $x_{n+1}$. This gives a recursion that runs backward from the end of the window,

$$\lambda_n = \left(\frac{\partial M}{\partial x}\right)^T \lambda_{n+1} + \frac{\partial l}{\partial x_n} \tag{S6a}$$

with $\lambda_W = \partial l / \partial x_W$, because the last state has no next state, and $\partial l / \partial x_n = 0$ between the instants. The weights act at every step. At step n, they change $x_{n+1}$ by $\partial M / \partial \theta$, and the loss responds to a change of $x_{n+1}$ by $\lambda_{n+1}$. The gradient is the sum of these effects over the window,

$$g = \frac{dL}{d\theta} = \sum_{n=0}^{W-1} \left(\frac{\partial M}{\partial \theta}\right)^T \lambda_{n+1} \tag{S6b}$$

with both derivatives of M evaluated at $x_n$. Reverse-mode automatic differentiation evaluates (S6a) and (S6b) in one backward sweep over the window. It forms only products of a transposed Jacobian with a vector, never the matrices.

The matrix $\partial M / \partial x$ is the Jacobian of one model step. Each of its elements is the change of one variable of the next state for a small change of one variable of the current state. It contains the response of the dynamics and of the applied physics parameterizations, ResCu included. By (S6a), $\lambda_n$ is a sum over the later instants, in which the gradient of each contribution to the loss is multiplied by one transposed Jacobian for every step in between. If the Jacobians amplify perturbations, as in a chaotic model, $\lambda_n$ and the gradient $g$ grow with the length of the window.

The applied physics parameterizations enter the Jacobian in two further ways. The outputs of ResCu pass through them and return to the state that the network reads at the next step, which closes a feedback loop. Several of them contain thresholds and switches. The gradient is steep or discontinuous where these act, and this is a further source of noisy gradients. The parts that come from the loop, from the dynamics and from these switches have not been separated.

The four steps of Section 2.3 of the main text are written here as (S7) to (S9). For each episode i of an update, $\|g_i\|$ is the global norm of its gradient over all weight arrays. The episode is dropped, $w_i = 0$, when its loss or gradient is not finite or when $\|g_i\| > D$ with $D = 5 \times 10^6$, and kept, $w_i = 1$, otherwise. Every kept gradient is clipped to unit norm,

$$\hat{g}_i = g_i \, min(1, 1 / \|g_i\|) \tag{S7}$$

the update direction is the weighted mean of the kept episodes,

$$\bar{g} = \frac{\sum_{i=1}^{N} w_i \hat{g}_i}{\sum_{i=1}^{N} w_i} \tag{S8}$$

with N = 6 episodes per update, and Adam takes the step from $\bar{g}$, with $\hat{m}_s$ and $\hat{v}_s$ its bias-corrected first and second moments ($\beta_1$ 0.9, $\beta_2$ 0.999, ε $10^{-8}$) and a linear warm-up of the learning rate over the first 30 updates,

$$\theta_{s+1} = \theta_s - \eta_s \frac{\hat{m}_s}{\sqrt{\hat{v}_s} + \varepsilon}, \eta_s = \eta min\left(1, \frac{s+1}{30}\right) \tag{S9}$$

with $\eta = 1.5 \times 10^{-5}$.

D is four orders of magnitude above the median raw norm of a kept 4-day episode in the second pass, so the drop removes only episodes whose backward pass has become chaotic. The dropped fraction rises before the loss does when the training becomes unstable. Every divergence that we observed followed an epoch in which the dropped fraction rose from one block of 30 updates to the next. The clip works because the size of a raw gradient contains little information about the error of the network. It depends on how the step Jacobian amplifies perturbations along the window, the failure mode described by Metz et al. (2021). A mean of the raw gradients would therefore follow the episode with the largest norm. With (S7), all kept episodes count equally. Adam (S9; Kingma & Ba, 2014) is invariant to a constant scaling of $\bar{g}$ apart from ε, so the clip sets the direction of the step and the learning rate sets its length. Because $\beta_2$ = 0.999 gives Adam a memory of about a thousand updates for the squared gradient, one very large raw gradient would shorten the steps for that long. The clip per episode avoids this.

Equation (S7) is the per-example clip of Abadi et al. (2016) with a unit bound. The threshold clip was introduced for the exploding gradients of unrolled recurrent networks (Pascanu et al., 2013), and a W-step window of the model is such a network. In geoscience, Frezat et al. (2022) trained a turbulence closure through a differentiable solver over trajectories. NeuralGCM reports no gradient clipping and uses Adam with $\beta_2$ = 0.95 and a 2000-update warm-up (Kochkov et al., 2024). Its memory of the squared gradient is about 20 updates, so the effect of a very large gradient disappears quickly.

Three measures make the gradient affordable. First, the window is integrated as 6-hour groups of 12 steps under gradient checkpointing. The forward pass stores only the model state at the start of each group, and the backward sweep recomputes each group from that state when its adjoint is needed, so a 4-day episode fits in the 80 GB of one A100. A gradient call costs about four times the forward integration of the window, measured on 2-day episodes. Second, radiation is called only every fourth step, also in the backward pass. Third, the episodes of an update are distributed one per GPU and accumulated over two sub-batches. An epoch takes 22 and 43 hours of wall-clock time at 2-day and 4-day windows on three 80 GB A100 GPUs of one server (the memory use and the run times are those of the JCM version used here and may differ in the newest version).

**Table S2.** The two passes of the training (Section 2.3 of the main text), with the precipitation RMS error against IMERG (mm/day) and pattern correlation of the prescribed-flux free runs, for March to December of the first year as in Figure S1. The first column gives the configuration of the free run. The offline-trained network was run in the configuration of the first pass, with the cloud network and the humidity relaxation of Text S1, so the scores of the two passes are not strictly comparable.

| Run as in | Stage and saved epoch | First year, RMS error and correlation |
| --- | --- | --- |
| First pass | Offline-trained ResCu | 1.82, 0.66 |
| First pass | First pass, 12-hour windows (3 epochs) and 1-day windows (4 epochs) | 1.72, 0.72 |
| First pass | First pass, 2-day windows, epoch 1 | 1.53, 0.78 |
| First pass | First pass, 2-day windows, epoch 2 | 1.56, 0.78 |
| First pass | First pass, 4-day windows, epoch 1 | 1.49, 0.80 |
| First pass | First pass, 4-day windows, epoch 2 | 1.47, 0.80 |
| First pass | First pass, 4-day windows, epoch 3 | 1.43, 0.81 |
| First pass | First pass, 4-day windows, epoch 4 | 1.41, 0.82 |
| Second pass | Second pass, 2-day windows, epoch 1 | 1.54, 0.77 |
| Second pass | Second pass, 2-day windows, epoch 2 | 1.61, 0.75 |
| Second pass | Second pass, 2-day windows, epoch 3 | 1.39, 0.82 |
| Second pass | Second pass, 4-day windows, epoch 1 | 1.35, 0.83 |
| Second pass | Second pass, 4-day windows, epoch 2 (evaluated in the main text) | 1.25, 0.86 |

## Text S4. Evaluation details

Table S3 lists the data and the processing of the hindcasts, the free runs and the diurnal cycle. The scores of a composite map itself would be better than the scores in its panel title, which are averages over the starts, since averaging the maps removes the unpredictable part of the rain. The diurnal cycle is analysed as in Yuval et al. (2026).

**Table S3.** Data and processing of the evaluation (Text S4).

| Item | Data and period | Processing and score |
| --- | --- | --- |
| Hindcasts with the offline-trained and the online-trained network | ERA5 state at 12 UTC on the 15th of each month of 2014, after the one-day spin-up of the training episodes | Free run for 60 days with prescribed ERA5 fluxes |
| Verification of daily precipitation | IMERG V06 Final daily means, regridded conservatively to the T63 grid | Scores of Section 2.4 of the main text. The tropical means are removed before the correlation |
| NeuralGCM hindcasts | Published 2.8-degree stochastic precipitation model (checkpoint v1_precip, stochastic_precip_2_8_deg; Yuval et al., 2026), started from ERA5 at the same 12 UTC times, 61 days, eight random seeds | Cumulative precipitation differenced to daily means and interpolated to T63. The single member is seed 0 and the ensemble mean is the average of the eight |
| ECMWF reforecasts | Extended-range reforecasts of the 2025 operational system in the S2S database (Vitart et al., 2017), the control and 10 perturbed members started at 00 UTC on the same dates for the hindcast year 2014, 46 days | Total precipitation at 1.5 degrees accumulated from the start, differenced to daily means, interpolated to T63 and scored against the IMERG days from 00 UTC |
| Free runs for the climatology | ERA5 state of 1 January 2000, prescribed ERA5 fluxes from the 2000 to 2005 flux file, 1830 days | Months 3 to 60 compared with IMERG and with the AMIP run of the NeuralGCM precipitation model (Yuval et al., 2026), both for 2001 to 2005. Regional means are area weighted, with the Maritime Continent from 10S to 8N and 95E to 150E |
| Zonal-mean temperature, humidity and winds | ERA5 monthly climatology of 1990 to 2010 on pressure levels | Model columns interpolated from their hybrid levels to the ERA5 levels, with levels below the surface left blank. The near-surface maps use 950 hPa, the lowest ERA5 level above ground almost everywhere |
| Cloud fraction and relative humidity | Free runs | Tropical (20S to 20N) mass-weighted column means over the levels below 100 hPa |
| Diurnal cycle of precipitation (Figure S5) | Hourly precipitation of the five-year prescribed-flux free run. IMERG 3-hourly product of 2001 and 2002 on the T63 grid. NeuralGCM 3-hourly output of its 2001 to 2005 AMIP run at 2.8 degrees. ERA5 hourly total precipitation of 2001 and 2002 on the 1-degree grid of the analysis-ready cloud-optimized ERA5 archive | Composite by local solar time in 3-hour bins, each hour contributing to a bin in proportion to its overlap with it, for July north of the equator and January south of it, fitted with its mean and its diurnal and semidiurnal harmonics. The local solar time of the maximum is taken from the diurnal harmonic. Points where the monthly mean is below 0.75 mm/day or the diurnal amplitude is below a tenth of the mean are masked. The phase error is the circular mean absolute difference from IMERG over land between 60S and 60N. The peak times in the main text are those of the diurnal harmonic of the mean cycle over the same land |

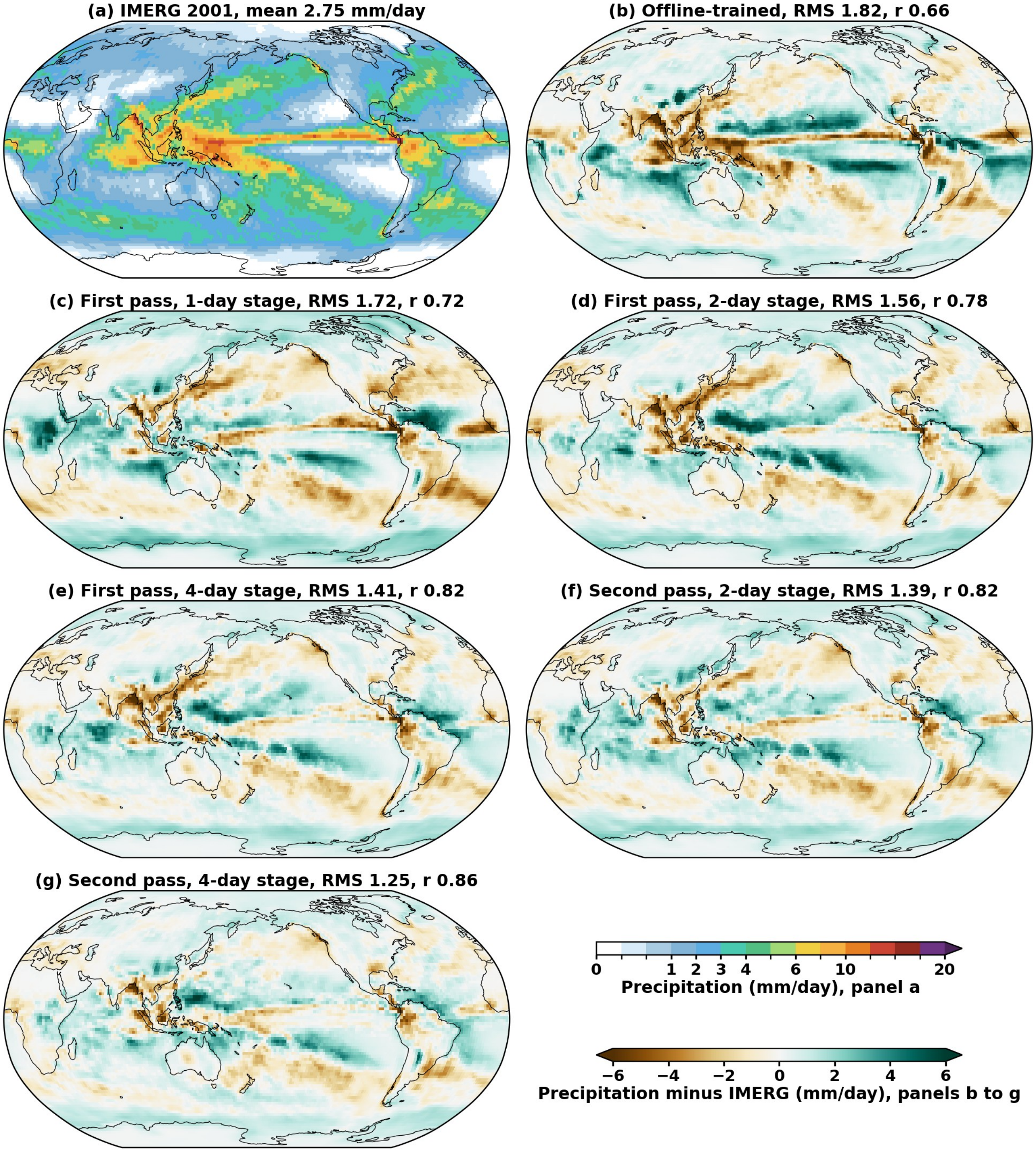

**Figure S1.** First-year precipitation error at the end of each training stage. March to December of the prescribed-flux free runs. (a) IMERG 2001 and the differences from it for (b) the offline-trained network, (c to e) the first pass after its 12-hour and 1-day stages, its 2-day stage and its 4-day stage, and (f, g) the second pass after its 2-day and 4-day stages. The titles give the RMS error (mm/day) and the pattern correlation r (Table S2).

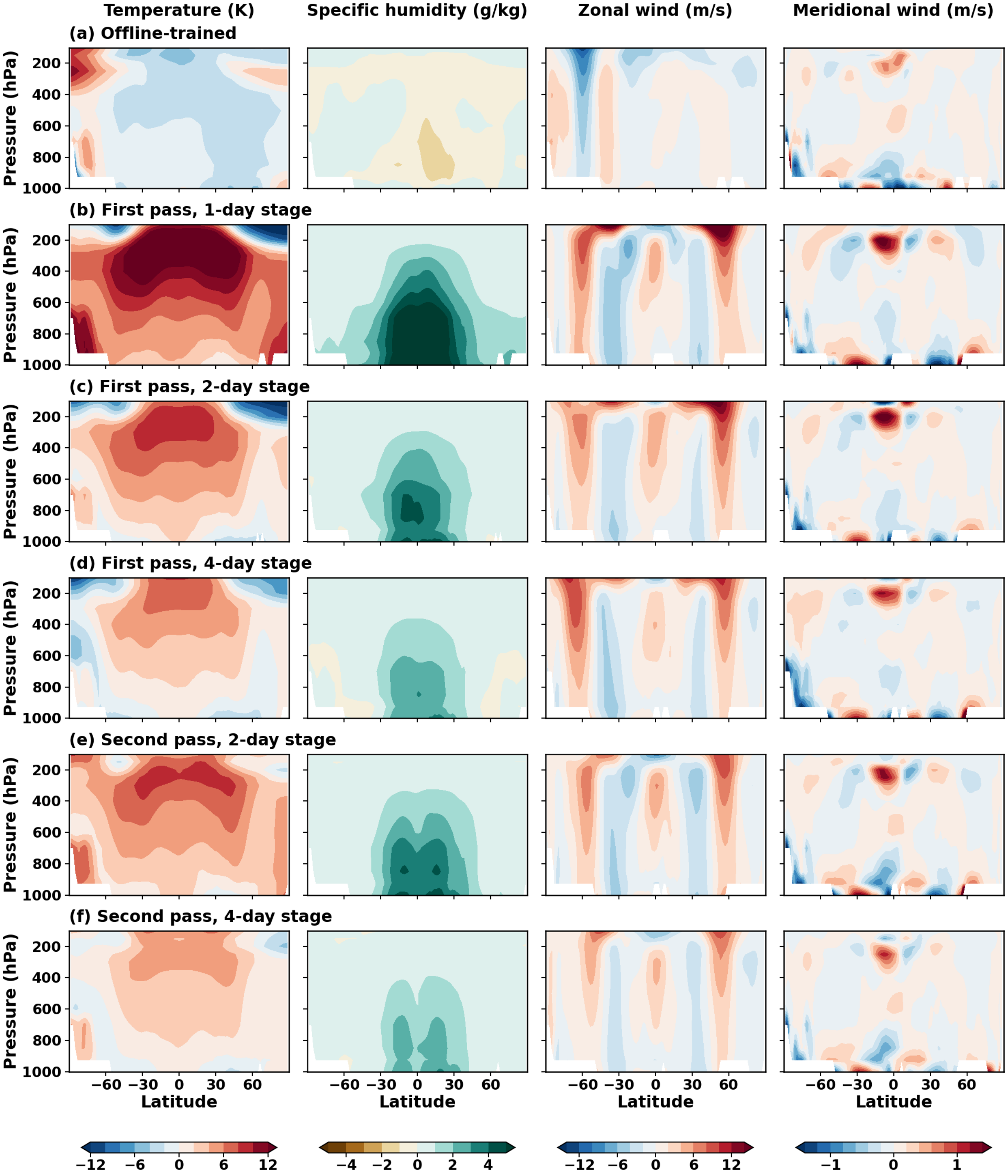

**Figure S2.** Zonal-mean biases at the end of each training stage. Temperature, specific humidity, zonal wind and meridional wind (columns) for April to December of the first year of the prescribed-flux free runs, minus the ERA5 climatology of 1990 to 2010 for the same months. (a) The offline-trained network, (b to d) the first pass after its 12-hour and 1-day stages, its 2-day stage and its 4-day stage, and (e, f) the second pass after its 2-day and 4-day stages.

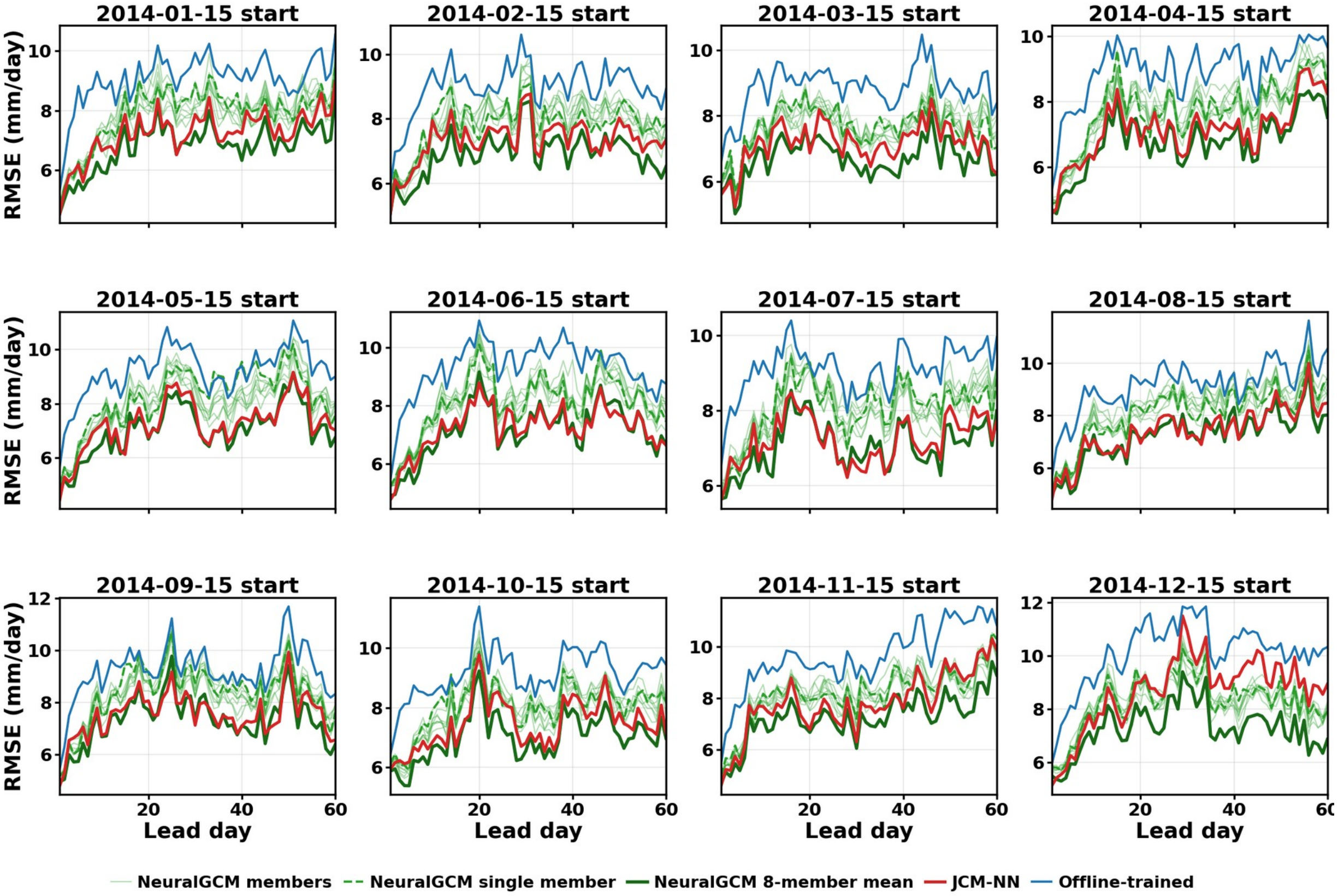

**Figure S3.** Precipitation error by lead day of every held-out start. Area-weighted RMSE of daily precipitation against IMERG to day 60 for each of the 12 starts of 2014, for JCM-NN (red), the offline-trained network (blue), the eight NeuralGCM members (thin green), their mean (thick green) and the single member (dashed green).

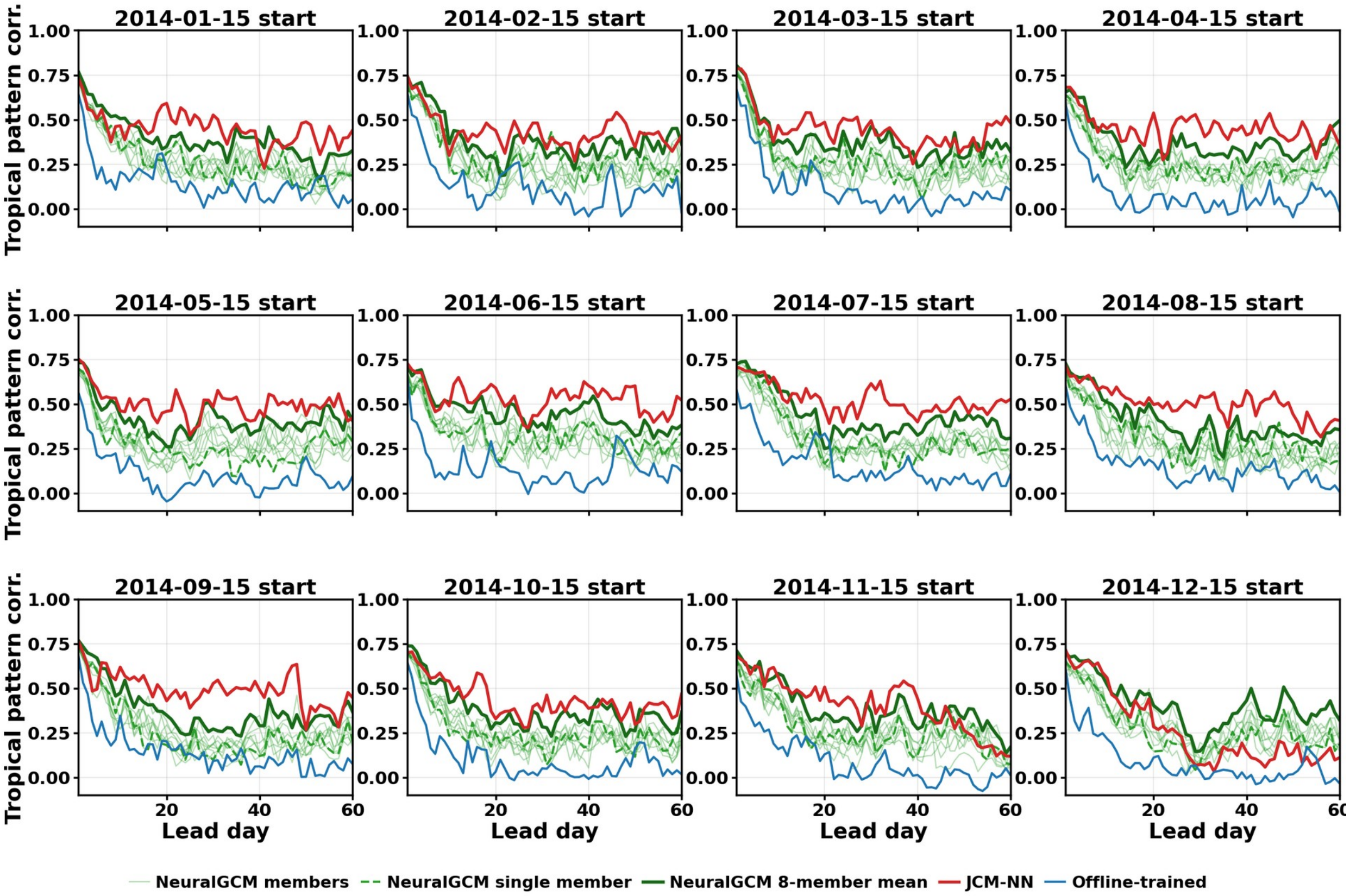

**Figure S4. Tropical pattern correlation by lead day of every held-out start.** As Figure S3 for the pattern correlation of daily precipitation against IMERG between 20S and 20N.

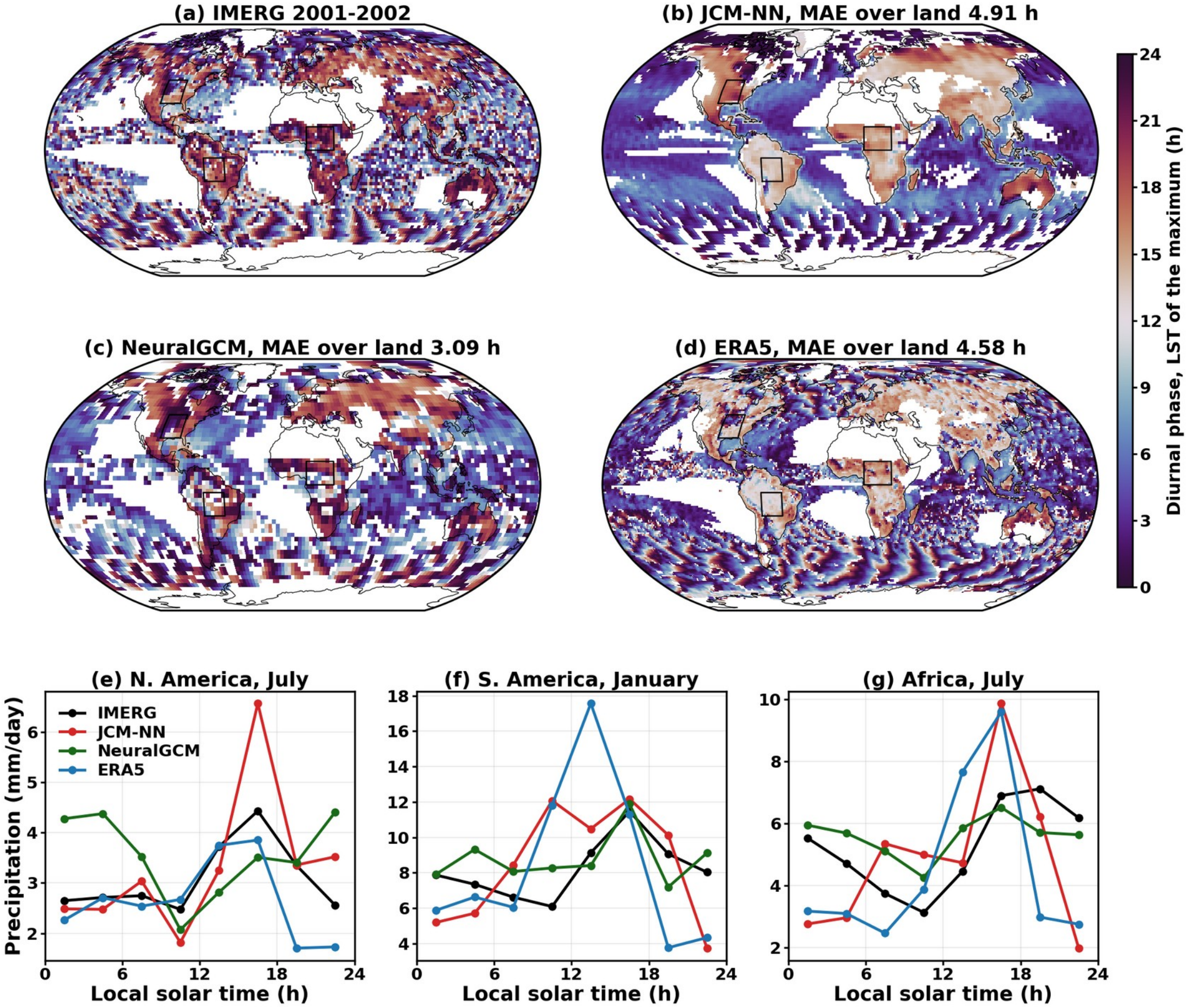

**Figure S5.** Summertime diurnal cycle of precipitation, after Figure 6 of Yuval et al. (2026). (a to d) Local solar time of the daily maximum, from the diurnal harmonic of the 3-hourly composite, July north of the equator and January south of it, for (a) IMERG 2001 to 2002, (b) JCM-NN, five years of the prescribed-flux free run, (c) the NeuralGCM precipitation model 2001 to 2005 and (d) ERA5 2001 to 2002. The titles give the mean absolute phase error over land against IMERG. Areas are white where the monthly mean is below 0.75 mm/day or the diurnal amplitude is below a tenth of the mean. (e to g) Composite diurnal cycle over the North America, South America and Africa boxes drawn in (a to d).

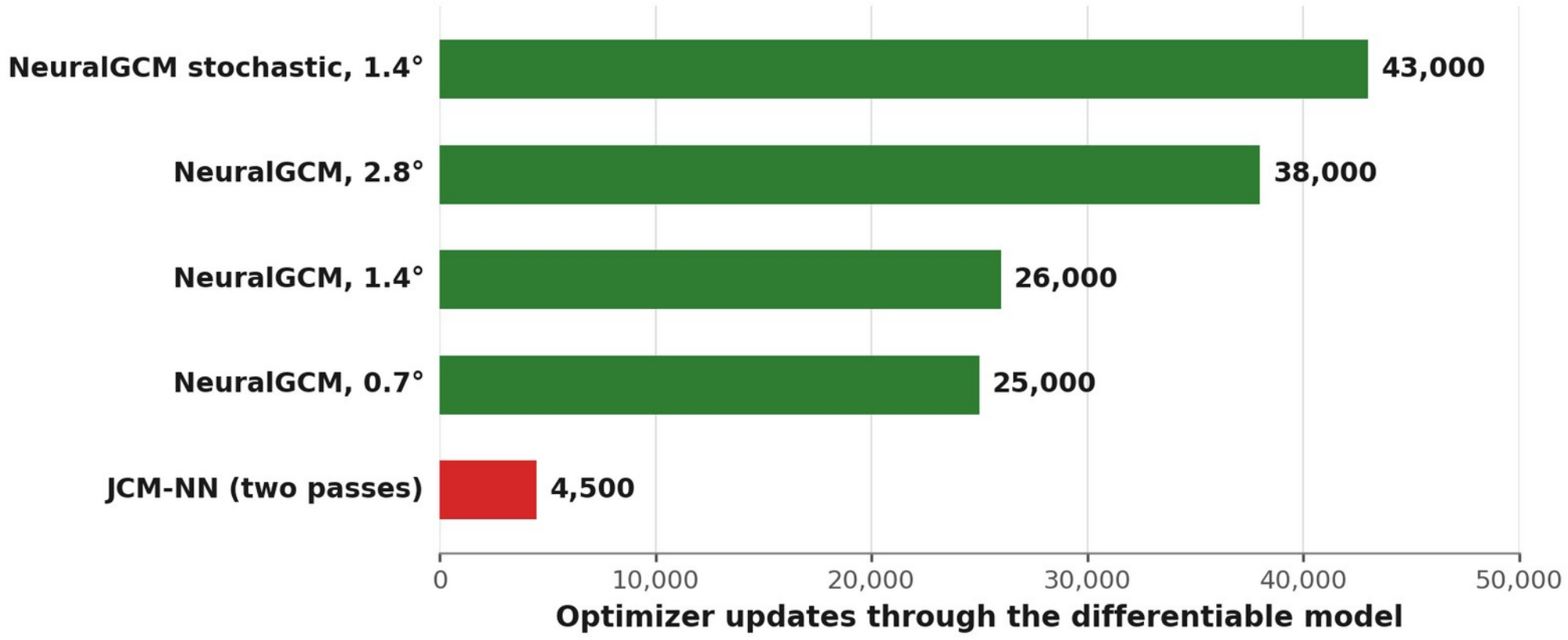

**Figure S6.** Optimizer updates through the differentiable model. The four NeuralGCM models of Kochkov et al. (2024, their Supplementary Table 4, 16 forecasts per update) and the JCM-NN training, counted from the offline-trained ResCu through both passes (4 to 6 forecasts per update).